\pdfoutput=1
\documentclass[11pt,a4paper]{article}

\usepackage[T1]{fontenc}
\usepackage[utf8]{inputenc}
\usepackage{mathptmx}
\usepackage[margin=2.5cm]{geometry}
\usepackage{microtype}
\usepackage{booktabs}
\usepackage{tabularx}
\usepackage{colortbl}
\usepackage[font=small,labelfont=bf]{caption}
\usepackage{url}
\usepackage{xcolor}
\usepackage{tikz}
\usetikzlibrary{positioning,arrows.meta}
\usepackage[hidelinks]{hyperref}

\DeclareUnicodeCharacter{1E63}{\d{s}}  % ṣ
\DeclareUnicodeCharacter{1E62}{\d{S}}  % Ṣ
\DeclareUnicodeCharacter{1E47}{\d{n}}  % ṇ
\DeclareUnicodeCharacter{1E6D}{\d{t}}  % ṭ
\DeclareUnicodeCharacter{1E0D}{\d{d}}  % ḍ
\DeclareUnicodeCharacter{1E5B}{\d{r}}  % ṛ
\DeclareUnicodeCharacter{1E43}{\d{m}}  % ṃ
\DeclareUnicodeCharacter{1E25}{\d{h}}  % ḥ
\DeclareUnicodeCharacter{1E45}{\.{n}}  % ṅ
\DeclareUnicodeCharacter{1E37}{\d{l}}  % ḷ

\newcommand{\softrule}{\arrayrulecolor{black!22}\specialrule{0.4pt}{2pt}{2pt}\arrayrulecolor{black}}
\newcommand{\site}[1]{\url{https://heritage.iitk.ac.in#1}}

\title{Heritage Scripture Server: A Research Portal on Knowledge\\
  Organisation and Interaction Design for Indian Heritage Texts}
\author{
    \begin{tabular}{cc}
    Vijendra Kushwaha & Arnab Bhattacharya \\
		\url{vijendra.iitk@gmail.com} & \url{arnabb@iitk.ac.in}
    \end{tabular}
 }
\date{
  ŚIKṢĀ: Study Centre for Indian Knowledge System for Holistic Advancement,
\\
  Indian Institute of Technology Kanpur\\[2pt]
  \small \url{https://heritage.iitk.ac.in/}%
}

\begin{document}
\maketitle

\begin{abstract}
The Heritage Scripture Server (HSS), also called the Grantha-Saṅgraha
Server (in Sanskrit, Grantha-Saṅgraha-Sevaka), is a research project at the Indian Institute of Technology Kanpur on classical Indian texts. It asks how such texts can be
organised and represented as knowledge, and it designs and engineers the
ways people meet them: the interfaces that show them, on a screen, as
recitation, by voice or to another program, and the interactions through
which readers study, practise and contribute. The work is done in the
open, on a public portal at \url{https://heritage.iitk.ac.in/}, which
continues the Gita Supersite and the Heritage Websites built at IIT
Kanpur since 1989. The portal is the project's working ground: the same
content is held once and organised in several ways, each of which can be
tried. It shows 169 texts and about 1,76,000 verses, shown in ten
scripts, with over 50,000 verse translations in English and Hindi,
commentaries, word analysis, a concept
library drawn from the Amarakośa, recitations and games, through an
interface in English and eleven Indian languages. This paper is a technical
description of the system as it stands. It sets out the design
principles, the architecture (a reviewed Wiki as the source of truth, a
structured database downstream of it, and derived layers rebuilt from
that database), the interfaces for people and for programs, and the
limits of what is built. Two rules run through it. Interpretive
traditions (\emph{paramparā}) are never merged into one canonical
reading; and the authority and the rights of every work stay with the
people and institutions who prepared it.
%Citing this paper does not grant permission to use the works the portal shows.
\end{abstract}

\section{Introduction}

Classical Sanskrit literature is read in layers: a root text
(\emph{mūla}), commentaries written within particular schools, and
translations that inherit one school's reading or another's. Digital
collections often flatten these layers into one text and one
translation, as though the reading were settled. Generative models
sharpen the problem: asked what a verse means, they give one fluent
answer, usually the reading best represented on the English-language
web, and say nothing of the disagreement behind it.

The Heritage Scripture Server studies how such texts can be held and
shown without that flattening. It continues a line of work at IIT
Kanpur that began in 1989: \emph{Geeta Vaatika} (1992), the Gita
Supersite, and the Heritage Websites for the Upaniṣads, the Brahma
Sūtra, the works of Śaṅkara, the Rāmacaritamānasa and the Yoga
Sūtra~\cite{supersite}. The texts carry over from those sites. What is
new is how they are held: a collaborative wiki for editing, a structured
database fed from it under review, and layers of words, concepts and
relations built over the whole corpus.

The project's subject is not the texts themselves. It is how they can
be organised and represented as knowledge, and the design and
engineering of the interfaces and interactions through which people,
and programs, reach them. The portal is where that research is done. It
is a working system, used by readers, on which different ways of
structuring and presenting the same content are built and tried in the
open; some will work and some will not. The portal is not a publisher
and does not establish a text or settle its meaning. The texts,
translations, commentaries and recitations come from the publishers,
institutions, traditions and scholars who prepared them, and each text's
Sources page credits them. Errors of transcription or display are the
project's own.

Scholars who translate and review, reciters, institutions whose
editions the portal shows, developers who use its interfaces, and
authors of later papers on parts of the system need a stable reference
to it, which a URL alone does not provide. This paper is that reference.
Section~\ref{sec:principles} states the design principles,
Section~\ref{sec:collection} the collection,
Section~\ref{sec:architecture} the architecture,
Section~\ref{sec:interfaces} the interfaces for readers,
Section~\ref{sec:taking-part} how readers take part,
Section~\ref{sec:rights} the rights position and the interfaces for
programs, and Section~\ref{sec:limits} the limits and the work in
progress.

\section{Aims}

The project states three aims.

\begin{enumerate}\setlength\itemsep{2pt}
\item \textbf{Organise knowledge.} To study how heritage texts can be
  represented and organised as knowledge. The project does not hold
  most texts, or every translation and commentary, and does not set out
  to establish a text's authenticity.
\item \textbf{Design for reading and learning.} To find out by
  experiment how a reader gains most from these texts: seeing how
  different traditions read the same passage, learning a concept or a
  chapter in ways that are easier to see and to practise without giving
  up correctness, and contributing where a reader has something to add.
\item \textbf{Open many ways in.} To create inclusive ways of
  encountering, studying, teaching and extending this knowledge, across
  languages, scripts, media, interfaces, levels of learning, and modes
  of human--AI collaboration.
\end{enumerate}

The hoped-for result is new work in human--computer interaction for
heritage content and in digital humanities for India's knowledge
systems, and more people reading these texts for themselves.

\section{Design Principles}
\label{sec:principles}

Seven principles govern the design. Each is stated with the mechanism
that carries it, so that it can be checked against the system and not
only read.

\paragraph{1. Readings are never merged.} Where traditions read a
passage differently, the difference is the knowledge, and the system
keeps each reading apart with its source. A commentary or translation
is tied to its author, and through the author to a tradition; a word index keeps
each source's gloss separate; a stretch of verses that one source reads
as one unit is recorded as that source's reading, not as the text's
(Section~\ref{sec:architecture}). When the system has to choose what to
show, it chooses within a tradition for a given reader; it never
replaces the plurality with an average or a single ``best'' reading.

\paragraph{2. Every reading says where it came from.} Each interpretive
item carries a record of where it came from and where it stands in
review (Section~\ref{sec:envelope}). Text made by a language model is
marked as such in its history and in the interface.

\paragraph{3. The reader's frame decides the view.} What is shown
depends on a frame the reader sets: the traditions and works to read,
the script, the interface language and, in the agent experiments, the
reader's level. The reader declares the frame; the system does not
assign it, test for it or infer it.

\paragraph{4. No resistance the work does not require.} Any effort the
system demands that the work itself does not need is treated as a
defect, of the same order as losing data; the remedy is a change in the
system, never a demand on the reader. So games are played without
signing in, a search may be typed in any script or romanisation, the
interface speaks the reader's language, and every page has help that
answers questions in the reader's own words. The same test explains the
one gate the portal does keep: editing the wiki needs an account given
on a vetted application, because the work, a text others will read as
reliable, needs a contributor who can be held to account.

\paragraph{5. Identity is fixed by the text; interpretation is layered
over it.} A verse number holds only its own verse. Where a source joins
verses for its translation or comment, the joining is recorded on that
source's work, never by merging verse numbers. A verse's citation is
independent of the paths that lead to it: a text may be arranged in
several ways, and every arrangement reaches the same addressable verse.

\paragraph{6. Everything is addressable and can be spoken.} Every unit
is reached by a text code and a reference, by people and programs alike.
The logic behind each page lives in service functions that a voice
interface or an agent can call, not in the page, and each artifact has a
form that can be read aloud; recitation by a person comes first, and
machine speech is a marked fallback.

\paragraph{7. Derived layers are rebuilt, not edited.} Search indexes,
word indexes, reading units, concept occurrences and game questions are
computed from the content by named commands and can be dropped and
rebuilt at any time. Only the content, and the record of how it came to
be, is kept by hand.

\section{The Collection}
\label{sec:collection}

Table~\ref{tab:corpus} lists the largest texts and the totals. The
collection spans epic, purāṇic, philosophical and devotional literature,
including the Vālmīki Rāmāyaṇa in all seven kāṇḍas, Madhva's works (the
Sarvamūla), works of Śaṅkara, the principal Upaniṣads with their
commentaries, the Yoga Sūtras with the Vyāsa \emph{bhāṣya} and Bhoja's
\emph{vṛtti}, seven Gītās beside the Bhagavad Gītā, Tulsīdās's
Rāmacaritamānasa, Bhānubhakta's Nepālī Rāmāyaṇa, a first text of Kashmir
Śaivism (Abhinavagupta's Tantrasāra), and a subhāṣita anthology tagged
by metre, rasa and theme. Texts are gathered into groups (for example the
Upaniṣads, or the Gītā Saṅgraha) and can be browsed by field, tradition,
language and form.

\begin{table}[t]
\centering\small
\begin{tabular}{lr@{\hspace{2.5em}}lr}
\toprule
Text & Verses & Text & Verses\\
\midrule
Mahābhārata & 73,817 & Prapañca-sāra & 2,403\\
Yoga-Vāsiṣṭha & 28,162 & Bhāgavata-tātparya-nirṇaya & 2,335\\
Vālmīki Rāmāyaṇa & 23,720 & Anuvyākhyāna & 1,704\\
Subhāṣita-saṅgraha & 19,453 & Bhānubhakta's Rāmāyaṇa & 1,317\\
Mahābhārata-tātparya-nirṇaya & 5,059 & Uddhava Gītā & 1,080\\
\midrule
\multicolumn{4}{l}{All texts: 169 \quad Verses: 175,989}\\
\multicolumn{4}{l}{Verse translations: over 50,000 (English and Hindi) \quad
Commentary passages: over 56,000 (39 works)}\\
\bottomrule
\end{tabular}
\caption{The ten largest texts by verse count, and totals, as of
29 November 2026.}
\label{tab:corpus}
\end{table}

Coverage is uneven. The content is in Sanskrit (with Nepali, Hindi
and Awadhi texts), shown in ten scripts, and its translations and
modern commentaries are in English and Hindi. The interface is in more
languages than the content (Section~\ref{sec:interfaces}). About 5,200
further verse translations are machine drafts, held out of
readers' view until a person corrects or accepts them. Most are in
English and Hindi; a few hundred, for parts of the Gītā, are in
eighteen other languages and are open as correction tasks
(Section~\ref{sec:taking-part}). Some texts carry only the root text, and some
are not yet complete. The Bhagavad Gītā is the most fully layered:
every verse has several translations, commentaries from more than one
school, a word split, a commentator's word-by-word key, recitations by
more than one reciter, and talks linked to the verses they discuss.

\section{Architecture}
\label{sec:architecture}

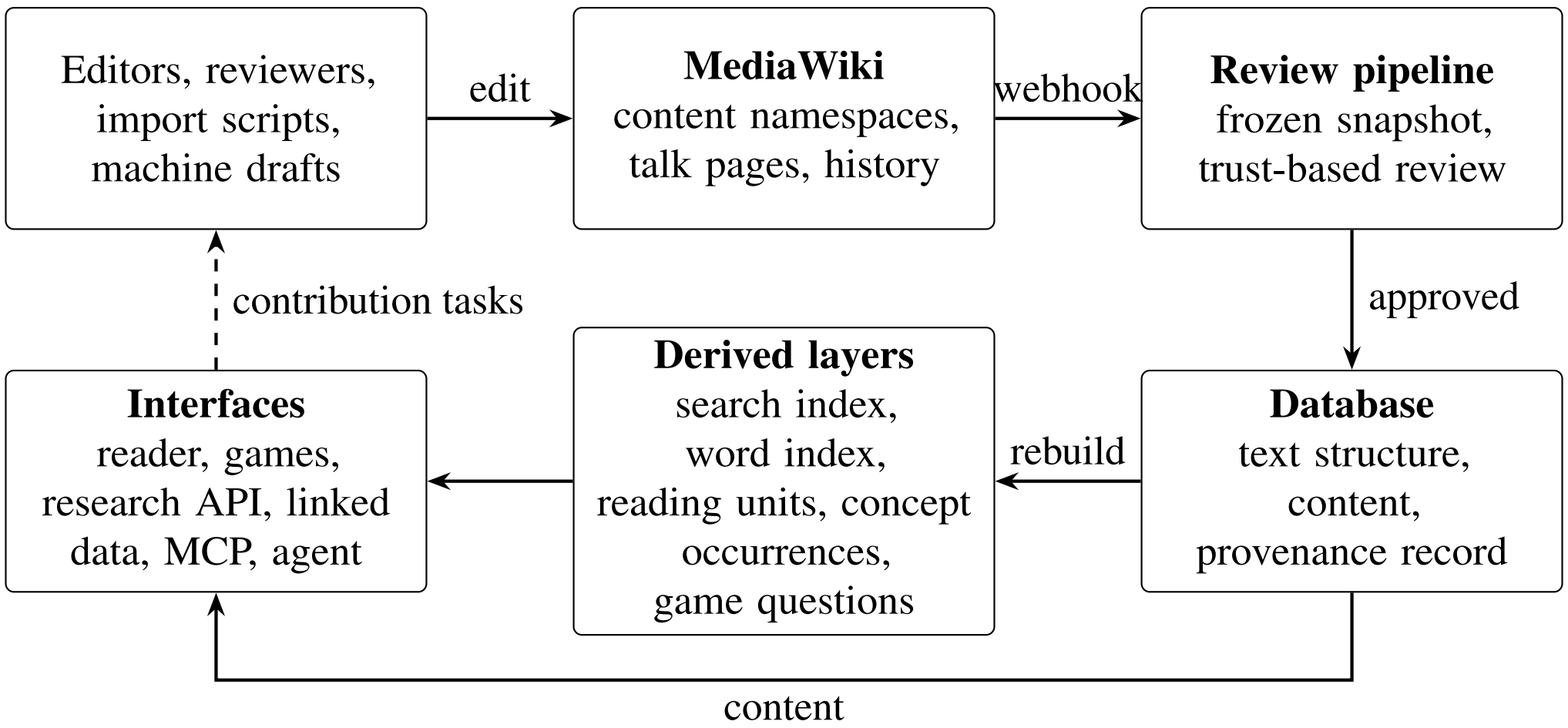
\begin{figure}[t]
\centering
\begin{tikzpicture}[
  font=\small,
  box/.style={draw, rounded corners=2pt, align=center, inner sep=3pt,
              minimum height=1.9cm, text width=3.4cm},
  arr/.style={-{Stealth[length=2mm]}, thick},
  node distance=1.2cm and 1.25cm]
\node[box] (who) {Editors, reviewers,\\import scripts,\\machine drafts};
\node[box, right=of who] (wiki) {\textbf{MediaWiki}\\content namespaces,\\talk pages, history};
\node[box, right=of wiki] (sync) {\textbf{Review pipeline}\\frozen snapshot,\\trust-based review};
\node[box, below=of sync] (db) {\textbf{Database}\\text structure,\\content,\\provenance record};
\node[box, left=of db] (derived) {\textbf{Derived layers}\\search index, word index,\\reading units, concept\\occurrences, game questions};
\node[box, left=of derived] (ui) {\textbf{Interfaces}\\reader, games,\\research API, linked\\data, MCP, agent};
\draw[arr] (who) -- node[above]{edit} (wiki);
\draw[arr] (wiki) -- node[above]{webhook} (sync);
\draw[arr] (sync) -- node[right]{approved} (db);
\draw[arr] (db) -- node[above]{rebuild} (derived);
\draw[arr] (derived) -- (ui);
\draw[arr] (db.south) -- ++(0,-0.75) -| node[pos=0.25,below]{content} (ui.south);
\draw[arr, dashed] (ui.north) -- node[right]{contribution tasks} (who.south);
\end{tikzpicture}
\caption{The flow of content. The wiki holds the content and the record
of how it came to be; the database holds a reviewed, structured copy;
derived layers are computed from the database and can be rebuilt at any
time. Answers to the short contribution tasks return as edits or as
rows with their own record of origin (Section~\ref{sec:taking-part}).}
\label{fig:architecture}
\end{figure}

Figure~\ref{fig:architecture} shows the flow. People and programs edit
a wiki; each edit is captured, reviewed and written to a database; the
database feeds derived layers; and the interfaces read from both.

\subsection{Stack}

The application server is Django with PostgreSQL (with the
\texttt{pg\_trgm} extension) and a Redis cache;
the reader is a React single-page application; content is edited in
MediaWiki. The application is split into modules by concern: text
structure and content, word analysis, the concept library, search,
review and synchronisation, localisation, the works made on a text,
games, contribution tasks, help, the public API and the agent tools. The
dependency between them runs one way: the review pipeline knows nothing
of the content models it feeds.

\subsection{Wiki as the Source of Truth}

All content is written in a MediaWiki instance, in separate namespaces
for root text, translations, commentaries, transliterations, word
analysis and recitations. Every save by an editor sends a signed webhook to the
application server, which captures an immutable snapshot of the edit
and moves it through a review state machine (\emph{pending}
$\rightarrow$ \emph{in review} $\rightarrow$ \emph{approved}
$\rightarrow$ \emph{synced}, with \emph{rejected} and
\emph{superseded}). A newer revision of the same page supersedes an
unreviewed older one. The review an edit needs depends on the editor's
trust level: edits by anonymous and registered editors are reviewed by
hand; a trusted editor's minor edit, and a staff edit, are set to pass
after a grace period in which a reviewer may stop them. The project's own import
scripts edit through marked bot accounts and write the database
themselves, outside the review queue; their edits appear in each page's history like any
other~\cite{semantics26}. Wiki accounts are given only on a vetted
application (\site{/take-part/wiki-account}).

\paragraph{Why a Wiki.} A database row holds the latest state of a
thing. Work on these texts needs more than that: how a reading came to
be, who changed it, and why one reading was chosen over another.
MediaWiki gives all of this as part of its ordinary working, where a
database would need it designed, built and kept up table by table.
\begin{itemize}\setlength\itemsep{1pt}
\item \textbf{Every version is kept.} Each save is a new revision with
  its author, time and a one-line summary of the change. Any two
  versions can be compared, and undoing an edit is itself a new edit, so
  correcting a mistake never destroys what was there.
\item \textbf{The reasons stay with the text.} Every page has a talk
  page, so the discussion of why a reading was chosen sits beside the
  reading and is versioned like it. Review of machine drafts happens
  there: the talk page names the model, the date and what the model was
  given, and a reviewer's vote or promotion is a template on that page,
  recorded as an edit and acted on by the application.
\item \textbf{Decisions are open.} Page histories, the list of recent
  changes and the wiki's own API are public. Anyone can see what was
  changed, by whom and on what grounds, and can study that record
  later; the wiki held over 776,000 edits on 29 November 2026.
\item \textbf{Authorship is recorded edit by edit.} Each contributor's
  work is listed under their name. This is what lets the project credit
  the people who made material on the portal, and license that material
  (Section~\ref{sec:rights}).
\item \textbf{Machines work under the same rules.} A language model's
  draft enters as a marked edit by a named contributor, open to the
  same history, comparison and review as a person's, and never as a
  silent write to a table.
\item \textbf{The way of working is widely known.} Editing with a
  summary, discussing on the talk page, watching a page and reverting an
  edit follow conventions that many scholars and volunteers already
  know from Wikipedia. A contributor does not have to learn a tool made
  only for this project.
\end{itemize}
The database is downstream of the wiki. It holds a frozen copy of each
edit and serves the content in structured form, for navigation, search
and programs; a content row can be re-created from its wiki page, while
the record of how the content came to be lives in the wiki alone. The
division has a limit. Rows made by rule, or pooled from the short
contribution tasks, such as word indexes and verse keywords, are held in
the database alone, each with its own record of origin. The wiki is
kept for text that people write, and may dispute.

\subsection{Text Structure and Addresses}

A text belongs to a taxonomy of genre and source class, and may belong
to groups. Its body is a tree of sections (kāṇḍa, sarga, adhyāya,
\ldots) ending in verses. Every placeable unit (text, section, verse, or
an imposed grouping) also has one identity row, with its position held
as a separate placement edge, so that one traversal serves every depth. A text may have several
\emph{arrangements}: the canonical sequence used for citation, an
editorial thematic grouping, or a topical index. An arrangement governs
only the path to a verse, never its identity.

Every verse is addressed by text code and reference (e.g.\
\texttt{SBG 2.47}, served at \site{/SBG/2.47}). From the reference the
system derives a numeric ordinal and a zero-padded sort key, which give
natural order and fast navigation inside very large texts. A resolver
turns any reference into the current page for people or into structured
data for programs (e.g.\ \site{/r/SBG/2.47}), so citations survive
reorganisation of the site.

Where a source reads a stretch of verse as one unit, for instance a
translation that runs from the middle of one verse to the end of the
next, the system stores a \emph{reading unit}: whose reading it is, and
where it starts and ends, to the half-line. Each verse number still
holds only its own verse; a page that reads a chapter through shows each
unit once with the works that render it.

\subsection{The Provenance Record}
\label{sec:envelope}

Translations and commentaries carry a record of origin: the kind of
source (a printed edition, an editor, an import, or a model), the
licence, and, for translations, the \emph{lifecycle} state in review.
Their tradition comes from their author's record. Newer kinds of
interpretive item (a rendering for a reader's level, a work anchored to
a verse, a concept map) carry the full record, with two fields more: the
\emph{method} by which the item was made and the producer's stated
\emph{confidence}; the tradition is then a field of the item itself,
blank for tradition-neutral. The
source of a revision is classified when it is synchronised, from markers
in the edit summary and the editor's account, not from the editor's
name. Machine drafts enter the lifecycle as drafts and stay out of
readers' view until a person promotes them. The project treats such
material as experimental: a way into the texts, not scholarship.

The registered traditions include Advaita, Viśiṣṭādvaita, Dvaita,
Śuddhādvaita, Acintya-bhedābheda, Śaiva, Classical Yoga, Sāṃkhya, Nyāya,
Vaiśeṣika, Pūrva-Mīmāṃsā, Buddhist and Jain, plus a tradition-neutral
category. The reader decides which traditions and works to see; the
portal never chooses one reading for them.

\subsection{Word Analysis}

The word layer has three parts. A \emph{word split} (\emph{padaccheda})
gives a verse's words as separate forms. A commentator's printed
word-by-word key, for the Gītā Swami Sivananda's~\cite{sivananda}, is
stored as rows, one per word, in that commentator's voice. A per-text
\emph{word index} is built from these keys: one entry per headword,
source and verse, never merged across sources, ordered both in the
Sanskrit alphabetical order and in roman order.

Beneath these is a model of a word's meaning in seven levels, each
containing the one before: (1) a gloss; (2) an expanded gloss; (3) the
word's grammatical identity (stem or root, case, number, person, tense);
(4) its structure (compound type and members); (5) the meanings of its
parts and how the form was built; (6) its role in the sentence and its
meaning there; and (7) what the commentators say of it, and where else
it occurs. The levels are stored as separate facts and composed when
read, so that a reader, a game or a program can ask for exactly the
depth it needs (\site{/api/shabdartha/SBG/2/47/?level=7}). The model is
present for every verse in structure; it has been filled so far for
sample verses of the Gītā.

\subsection{Derived Layers}

\paragraph{Search.} The search index holds one entry per artifact (a
verse's root text, each translation, each commentary passage), not one
per verse, so that a match is reported where it occurs. Every entry is
stored with a normalised form: text in any script is transliterated to
a common roman form and folded, and the query is normalised the same
way, so that a Devanāgarī, roman or regional-script query reaches the
same entries. Matching is by words, through full-text and trigram
indexes; a match is reported in the text and the artifact where it
occurs.

\paragraph{Concept library.} Concepts are drawn from the Amarakośa:
over 17,000 concepts with their senses, names across languages, and
relations between senses (broader and narrower, synonym and antonym,
part and whole, derivation). Their
occurrences in the verses are found by a lexical scan and stored as
derived links.

\paragraph{Other layers.} The word index, the reading units and the
game questions (Section~\ref{sec:taking-part}) are built the same way:
computed by a named command from the content, never typed, and rebuilt
when the content changes. Responses are cached per language and per
tradition, and the cache is cleared when a synchronised edit changes
what it holds. Pāda texts of recited verses are not stored; only the
timings at which a recording moves from one pāda to the next are, and
the text is cut from the verse when it is shown.

\paragraph{Checking the data.} A defect that can be stated as a property
of the data is checked over all of it, not by sampling pages: an
integrity command returns the rows that fail each check, such as texts
sharing one body, numbering gaps, counts unlike those declared, or
readings attached to the wrong verse.

\begin{table}[!t]
\centering\small
\begin{tabularx}{\textwidth}{@{}l X@{}}
\toprule[1.1pt]
\bf Surface & \bf What it tries \\
\midrule[0.6pt]
\multicolumn{2}{@{}l}{\emph{By the text's own order}}\\
Verse page & One verse with its original, transliteration, word analysis,
  translations and commentaries from several traditions, side by side.\\\softrule
Text, section, chapter & A text's structure (kāṇḍa, sarga, adhyāya,
  \ldots) with every way into it; texts with more than one traditional
  arrangement show each. A text's description follows the reader's
  chosen language where one exists.\\\softrule
Select and read & Choose verses, or a whole section, and the
  translations and commentaries to read them with; then read straight
  through, step from one section to the next, or see the section as a
  simple list.\\\softrule
Scripts & The original in ten scripts: Devanāgarī, Roman (IAST), Bengali,
  Gujarati, Gurmukhi, Kannada, Malayalam, Odia, Tamil and Telugu.\\\softrule
Compare & Two verses, chapters, translations or traditions' commentaries
  side by side.\\\softrule
Recitation & An index of recordings, continuous chanting
  (\emph{pārāyaṇam}) of chosen verses with the text following the audio,
  and a practice mode for learning verses by heart.\\
\midrule[0.6pt]
\multicolumn{2}{@{}l}{\emph{By word, concept and tradition}}\\
Word meanings, glossary & A commentator's word-by-word key for a verse,
  and a per-text word index that keeps each source's reading separate.\\\softrule
Search & A search in any script: Devanāgarī, Roman and regional-script
  queries are normalised to a common form, and each match is shown in
  the text and the artifact where it occurs.\\\softrule
Concept library & Concepts from the Amarakośa with their senses,
  names across languages and relations, linked to the verses they occur
  in.\\\softrule
Concept maps & Ideas and their relations drawn as readable graphs,
  including the Gita Supersite's maps.\\\softrule
Traditions & A page for each listed school: its teachings, texts and
  teachers, marked as reviewed or not by a scholar of that school.\\\softrule
Works & Music, recitation sets, lectures and essays made on a text,
  linked to the verses they cover, with their makers credited. A verse
  page lists the talks that discuss it, with the point in each talk
  where the verse begins.\\
\midrule[0.6pt]
\multicolumn{2}{@{}l}{\emph{By taking part}}\\
Games & Quiz games built from the texts (complete the verse, which
  chapter, which metre, word meaning, who speaks, word order, \ldots);
  anyone can play without signing in, and a wrong choice shows where it
  came from.\\\softrule
Contribute & Short tasks: naming keywords and categories, arranging a
  verse's words in prose order, and correcting translations.\\\softrule
Translation studio, workbench & Draft and review translations through the
  governed path; verify a machine translation word by word.\\\softrule
Take part, People & Ways to help, the wiki account application, and
  pages for authors, commentators, translators and contributors.\\
\bottomrule[1.1pt]
\end{tabularx}
\caption{Public surfaces of the portal, grouped by the way of organising
the content that each one tries.}
\label{tab:surfaces}
\end{table}

\subsection{Rendering for a Reader}

An experimental \emph{projection} service renders a verse for a
reader's frame: a level, which the reader declares (beginner,
intermediate, advanced or scholar), and a tradition. It chooses among the renderings held for that verse, falls
back in a fixed order so that the reader always receives something, and
returns, with every answer, the provenance record of what it chose, so
that the caller can say whose reading it is
(\site{/api/projection/SBG/12.1/}). Renderings are held so far for
the first five verses of Gītā chapter 12, at all four levels and without
a tradition; other verses fall back to a canonical translation, and say
so. An agent console uses this service and the retrieval tools
of Section~\ref{sec:rights} to answer a reader in turns, and a
demonstration at \site{/vani/} does so by voice.

%\clearpage
\section{Interfaces for Readers}
\label{sec:interfaces}

The same content is presented in several ways, and each is a public
page that can be tried. Table~\ref{tab:surfaces} lists them.

\paragraph{Interface languages.} The interface is available in English
and eleven Indian languages: Hindi, Assamese, Bengali, Gujarati, Kannada,
Malayalam, Marathi, Odia, Punjabi, Tamil and Telugu. One switch changes the
interface, the help, the site pages and, where one exists, a text's
description. Each language is held in its own files and loaded only
when a reader chooses it, so a language is added by adding its files.
The verse pages' own labels are, so far, in English.

\paragraph{Help.} Every page has its own help, drawn from a registry of
page descriptions that hold no data of their own. The same descriptions
are rendered as text, given a form that can be spoken, and used to answer a reader's question
in their own words; the index at \site{/help} gathers them.

\section{Participation}
\label{sec:taking-part}

The portal offers two kinds of exercise on the texts, and treats them
as one design. In a \emph{quiz game} the answer is known and is drawn
from the content: nine kinds of game hold 72,801 questions, generated
from the verse text, the division of the text, metre, rasa, speaker,
word meanings, word split and verse titles. Each question links to
the source of its answer, and each wrong option records where it was
taken from. In a \emph{contribution task} the answer is not yet known:
7,277 tasks are open, for naming a verse's keywords and categories,
putting its words in prose order (\emph{anvaya}), and correcting
machine-drafted translations of the Gītā in 20 languages. A task's answer converges when
there is agreement between contributors, and staff then promote it. A corrected translation reaches the corpus
through wiki review, as an edit to the content page; keywords,
categories and prose orders are written to their tables, with the
record of the task beside them.

The two kinds meet in shared fields: an accepted contribution becomes
content from which questions can be generated, so that what readers
settle together becomes what later readers play. The exercises are
derivative works: they are a layer over the organised content, and the
same organisation that serves reading makes them cheap to build, for the
portal or for anyone who holds texts in this form.

Each kind of game is tagged with the skill it asks for (recalling,
locating, associating, matching, ordering, categorising or identifying)
and its level in the revised Bloom's taxonomy~\cite{bloom} (remember,
understand or analyse), so that a set of games can be chosen by what it
exercises. Play can be kept to a single text.

\section{Rights, and What Leaves the Site}
\label{sec:rights}

Most of what the portal shows have been written by others. The project's
position follows from one fact about its history: the permissions that
publishers and institutions gave to the Gita Supersite were permissions
to show their works on an IIT Kanpur site. They were not permissions to
pass those works on. The project therefore holds no right in such works
that it could give to anyone else.

Content is sorted by who can give permission to use it. Each item
carries a licence code (public domain, a Creative Commons licence, ODbL,
a publisher's grant, all rights reserved, or unknown), and every
interface for programs gates on that code; a publisher's grant is held as
its own record, with its terms.
Ancient source texts, transliterations made from them, and pre-modern
Sanskrit commentaries need nobody's permission, and the project claims
no rights in them. Material made on the portal itself, that is, machine
drafts and community and editorial work done through its wiki, is the
only material the project can license. Works of modern authors and
publishers belong to their rights holders. This includes translations,
modern-language commentaries, and any of these shown in another script,
since a transliteration is the same work. The portal shows such works,
with credit, and gives no permission to use them. The server applies
the same position: known scrapers, and crawlers that gather text to
train AI models, are refused, and the wiki's working pages are closed
to crawlers.

A credit to the portal records where something was found; it is not a
permission, and the project accepts no acknowledgement for works it has
no right to release. The rights status shown with an item is a best
understanding, not a warranty. The terms of use, which are versioned and
may change, are in the portal's content licence at \site{/license}.
Rights holders who want a work changed,
credited differently or removed can write through \site{/contact}.

\paragraph{Interfaces for programs.} Within these limits the project
offers three research interfaces, which may change or be withdrawn.

\begin{itemize}\setlength\itemsep{1pt}
\item \textbf{Research API} (\site{/api/v1/}): read-only access, by text
  and verse reference, to source texts, pre-modern Sanskrit commentaries
  and material made on the portal. Works of modern authors are not
  served to outside key holders in any form; a request for one returns ``not found'' by design.
  A key lets a program ask questions; it does not transfer content to
  the key holder. Keys are requested at \site{/api-access};
  documentation is at \site{/api/docs/}, and an OpenAPI schema at
  \site{/api/schema/}.
\item \textbf{Linked data} (\site{/ontology/}): the project's OWL
  ontology, a live SKOS export of the concept and topic taxonomy in
  Turtle and JSON-LD, and an RDF export of verse identifiers, at present
  for the Bhagavad Gītā. The exports carry identifiers and relations,
  not the text of translations or commentaries. Verse pages also embed
  schema.org JSON-LD, rendered on the server.
\item \textbf{MCP server}: retrieval tools for AI agents over the Model
  Context Protocol (describing the corpus, listing texts, fetching a
  verse or its word split, search, and looking up concepts, their
  neighbours and their occurrences, word indexes and glossaries),
  authenticated by key; over thirty tools in all. Tools that return
  translations or commentaries pass them through a redaction step by
  licence, so each passage carries its source, tradition and rights
  status, and the full text of a work is returned only where that
  status allows it.
\end{itemize}

\section{Limitations and Work in Progress}
\label{sec:limits}

The system is uneven by design of its history, and the paper should be
read with that in mind. Translations other than English and Hindi are
few outside the Gītā. The seven-level word model and the contribution
tasks are present in structure across the corpus and wait for scholars
to fill them; most of what fills them so far is for the Gītā. The
traditions' pages are first drafts, each marked as reviewed or not.

Work in progress builds on the structures described here. The main
thread is word-by-word meaning for Bhagavad Gītā chapter 2: the levels
of Section~\ref{sec:architecture} filled from grammar tools below and
from the classical commentators' own glosses above, with a scholar
deciding each reading and the platform recording who did. Results of
that work, and of the exercises, will be reported separately.

A second thread tests knowledge claims anchored to verses: statements of
the form subject, predicate, object, each tied to a text and verse,
proposed by a rule or brought in from an outside knowledge graph,
checked by machine, and judged by named reviewers on blind score sheets.
A proposer's own confidence never accepts a claim. The pilot runs, so
far, outside the portal.

\section{Related Work}

HSS draws on and complements established Sanskrit resources: the GRETIL
e-text archive~\cite{gretil}, the Digital Corpus of Sanskrit~\cite{dcs},
the Sanskrit Heritage Platform~\cite{huet} and the Saṃsādhanī tools of
the University of Hyderabad~\cite{samsadhani}. Its distinguishing
commitments are the reviewed wiki-to-database pipeline, the treatment of
tradition as data and not as presentation, the separation of what the
text is from how a source reads it, and the sorting of content by who
can give permission for it. The governance pipeline and its provenance
model are described in detail in~\cite{semantics26}.

\section{Citation}

The readers must cite this paper when she refers to the portal, its design or its methods.
Individual verses should be cited by their stable address (for example
\site{/SBG/2.47}). Credit translations, commentaries and recordings to
the translators, editions and performers named on their pages.

%\begin{footnotesize}
%\begin{verbatim}
%@misc{hss2026,
%  author = {Kushwaha, Vijendra and Bhattacharya, Arnab},
%  title  = {Heritage Scripture Server: A Research Portal on Knowledge
%            Organisation and Interaction Design for Indian Heritage Texts},
%  year   = {2026},
%  eprint = {XXXX.XXXXX},
%  archivePrefix = {arXiv},
%  howpublished  = {\url{https://heritage.iitk.ac.in}}
%}
%\end{verbatim}
%\end{footnotesize}

\section*{Acknowledgements}

We thank the makers of the Gita Supersite and the Heritage
Websites at IIT Kanpur, on whose work this portal stands: Brahmachari
Vineet Chaitanya, who inspired the Supersite and shaped its design
principles; Dr.\ T.~V.~Prabhakar, who created and led the project; and Dr.\ T.~Archna,
who led its content, interface and proofreading. Dr.\ Prabhakar remains
the guiding light of the present work. His counsel still shapes how the
portal is built and run. We thank ŚIKṢĀ, the Study Centre for Indian
Knowledge System for Holistic Advancement, IIT Kanpur.

We thank the reciters and singers whose recordings are heard on the
portal: Swami Brahmananda, whose chanting of every verse of the Gītā is
used by his kind permission; Dr.\ T.~Archna, for her readings of the
Gītā's English and Hindi translations; Pt.\ Uma Kant Pathak ji, for the
Gītā Gāyan; and Dr.\ Dwaram Lakshmi, for the chanting of the
Bālakāṇḍa. We thank, too, all the translators, commentators,
translators of commentaries, publishers and makers of works whose work
the portal continues to present, much of it first gathered by the Gita
Supersite. They are named, text by text, at \site{/credits}, and the
fuller account of our gratitude is at \site{/gratitude}.
%% AUTHOR: funding / additional names, if any (open; hidden from the PDF 2026-11-15).

\enlargethispage{2\baselineskip}% keep the references on page 10

\end{document}